\documentclass[12pt,a4paper]{article}

\usepackage[a4paper,top=30mm,bottom=30mm,left=25mm,right=25mm]{geometry}
\usepackage[utf8]{inputenc}
\usepackage[english]{babel}
\usepackage{amsmath,amssymb}
\usepackage{graphicx}
\usepackage{booktabs}
\usepackage{parskip}
\usepackage{cite}
\usepackage{hyperref}

\hypersetup{
    colorlinks=true,
    linkcolor=blue,
    urlcolor=blue
}

\newcommand{\Rz}{R_{0}}
\newcommand{\psiz}{\psi_{0}}
\newcommand{\epst}{\varepsilon_{t}}
\newcommand{\Mtot}{M_{{\rm tot}}}
\newcommand{\redge}{r_{{\rm edge}}}
\newcommand{\vesc}{v_{{\rm esc}}}
\newcommand{\Msun}{M_{\odot}}

\title{\vspace*{1.5cm}
{\LARGE{\bf Reconstructing the
Milky Way's dark matter
halo from local dark matter experiments
}}}

\author{Luis Noah Hilgenberg$^{a}$, Joerg Jaeckel$^{a}$, Rohan Kulkarni$^{b,c}$\\[6pt]
\parbox{0.9\textwidth}{\centering\small
$^{a}$Institut f\"ur Theoretische Physik, Universit\"at Heidelberg, Philosophenweg 16, 69120 Heidelberg, Germany\\[2pt]
$^{b}$Department of Physics, Engineering Physics and Astronomy, Queen's University, Kingston, Ontario K7L 2S8, Canada\\[2pt]
$^{c}$Arthur B. McDonald Canadian Astroparticle Physics Research Institute, Queen's University, Kingston, Ontario K7L 2S8, Canada}}
\date{\today}

\begin{document}

\maketitle

\begin{abstract}
\noindent
Experiments aiming for the direct detection of wave-like dark matter often have the ability to measure the local (at the Sun's position in the Milky Way) dark matter velocity distribution within a relatively short amount of time.
We ask what such a measurement implies for the halo outside the solar radius.
For a spherical, isotropic halo in equilibrium, the density there depends only on the measured part of the distribution function. The outer halo therefore obeys a boundary-value problem set by that distribution, the local density and escape speed, and the requirement of finite total mass. We solve this problem for several example distributions.
We find that depending on the distribution there is more than one solution with positive mass enclosed inside the Sun's orbit around the center of the Milky Way.
The solutions differ in the size of the enclosed mass and therefore in the local circular speed around the Galactic center.
A measurement of this speed can thus select a solution.
While not aiming for a fully realistic treatment, we briefly discuss the influence of measurement uncertainties on the reconstruction.

\end{abstract}

\newpage

\tableofcontents

\newpage

{\renewcommand{\thefootnote}{*}\renewcommand{\theHfootnote}{ai-note}%
\section[Introduction]{Introduction\footnotemark}
\label{sec:intro}
\footnotetext{For the use of generative AI in preparing this paper, see the Acknowledgments.}}
\addtocounter{footnote}{-1}%

The direct detection of dark matter (DM) would, by itself, be a momentous discovery.
It would shed light on a large fraction of the energy and matter content of the Universe.%
\footnote{Establishing that we have discovered a dominant component of DM is actually a non-trivial task.
It typically requires additional input from experiment.
This is because in most DM experiments the measured signal is given by the product of the local DM density and a power of the coupling to the Standard Model, see, e.g., Refs.~\cite{Duda:2001ae,Bertone:2010rv,Dafni:2018tvj,Dandoy:2023zbi,Hoof:2024gfk}.}
Beyond that, it could also open a new window onto the cosmos and thereby start the field of DM astronomy.

In the present paper, we explore an example of DM astronomy that can be done very soon after the direct detection of wave-like DM (see, e.g., Refs.~\cite{Jaeckel:2010ni,Arias:2012az,Essig:2013lka,Marsh:2015xka,Hui:2021tkt,Adams:2022pbo,Jaeckel:2022kwg,OHare:2024nmr} for reviews).
Specifically, we perform a case study of how a single detector on Earth may reveal the structure of the DM halo.
The essential information we use for this purpose is the velocity distribution of the DM particles measured at our location in the Galaxy.%
\footnote{We assume a spherical, isotropic halo in equilibrium, and that the motion of the detector through the Galaxy has been removed from the data.
The velocity distribution then depends only on the speed.
The speed distribution therefore contains all the information we need, and in the following we mostly refer to it.}

\begin{figure}[tbp]
\centering
\includegraphics[width=\textwidth]{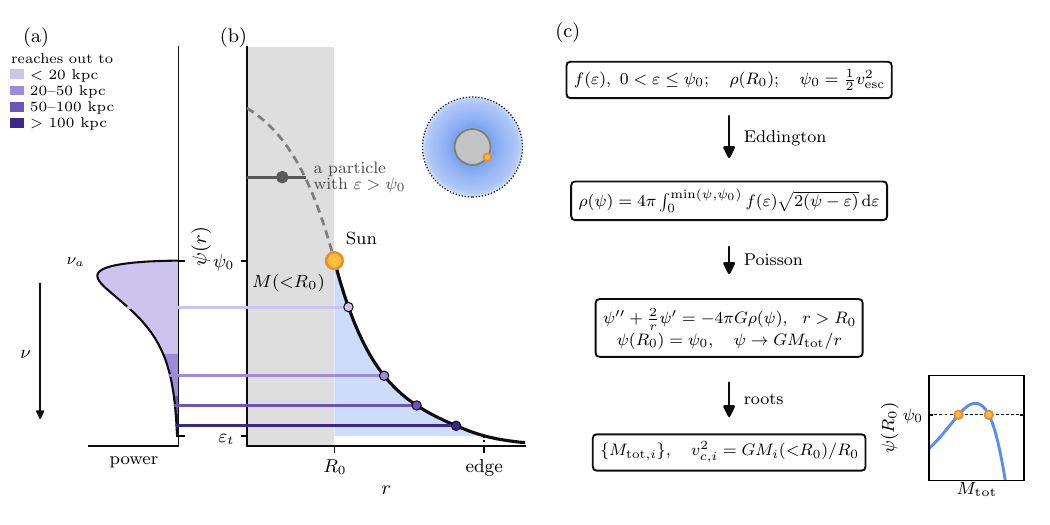}
\caption{
    Illustration of the problem and of our method. 
	(a) The spectrum that a haloscope at rest in the Galaxy would record for the truncated Maxwellian of Sec.~\ref{sec:df}, drawn on the vertical axis of (b). 
	A particle of relative energy $\varepsilon$ [Eq.~\eqref{eq:releps}] at the Sun, where the potential is defined to be $\psiz$, gives a photon of frequency $\nu_a + m_a(\psiz - \varepsilon)/h$, with $\nu_a = m_a c^2/h$ for an axion of mass $m_a$. The frequency thus increases downward from $\nu_a$ at $\psiz$ to the end of the line at the cutoff $\epst$ of the DF, and the colors mark how far out a particle of that energy can reach on the extended solution. 
	A detector moving with the Sun records this line spread out by that motion. 
	(b) Potential of the extended solution of the truncated Maxwellian (solid) against radius, with horizontal lines marking the radii open to a particle of relative energy $\varepsilon$ (dots), colored as in (a). 
	Particles with $\varepsilon > \psiz$ (gray) stay inside the Sun's orbit and give no signal, particles outside it have $\varepsilon \leq \psiz$, and the energies present in the halo lie between $\epst$ and $\psi(r)$ (blue). 
	The interior (gray, sketched potential dashed) enters only through $M(<\Rz)$. 
    Inset: the same  halo from outside, out to its edge (dotted), with the Sun on the boundary of the interior. 
    (c) The measured $f$, the local density and the escape speed give $\rho(\psi)$ through Eq.~\eqref{eq:eddington}, and Poisson's equation with $\psi(\Rz)=\psiz$ and a finite total mass has a discrete set of solutions, the roots of $\psi(\Rz)$ against $\Mtot$ (inset). 
    }
\label{fig:overview}
\end{figure}

Experiments searching for wave-like DM such as axions are likely to measure the speed or even the velocity distribution much better and faster than searches for weakly interacting massive particles (WIMPs).
In a WIMP search only the recoil energy of a nucleus is measured, which depends on both the speed and the unknown scattering angle.
The data therefore constrain only an integral over the velocity distribution, and reconstructing the distribution requires many events~\cite{Drees:2007hr,Fox:2010bz,Peter:2011eu}.
In a haloscope~\cite{Sikivie1983}, which converts DM axions into photons in a magnetic field, the photon energy equals the full energy of the DM particle.
The signal line is therefore a direct image of the local speed distribution~\cite{OHare2017,Foster2018} [see Fig.~\ref{fig:overview}(a)].%
\footnote{For axions it may also be possible to measure the direction of the DM velocity.
This can be done using the daily and annual modulation of the signal, or with haloscopes that are directionally sensitive~\cite{Irastorza:2012jq,Jaeckel:2015kea,OHare2017,Millar:2017eoc,Foster2018,Knirck:2018knd,Gramolin:2021mqv}.
For simplicity, in the present paper we only use the speed distribution.}
Its relative width is only about $10^{-6}$, but high-resolution searches have shown that it can be resolved with high precision~\cite{Duffy:2005ab,ADMX:2006kgb,ADMX:2023ctd,ADMX:2024pxg,Yi:2023jrq,Yi:2025ktq,Hatzon:2026yrv}.
Once the mass is known, an experiment can also stay at the corresponding frequency for a long time.
Since the signal-to-noise ratio grows as the square root of the integration time~\cite{Dicke:1946glx}, integrating for a year instead of the typical minute of a discovery scan improves it by a factor of several hundred.

Wave-like DM experiments thus have a good chance of providing a precise measurement of the local speed distribution.
We now ask how this information can teach us more about the DM halo of our Galaxy, specifically about the radial distribution of the DM density.
The logic of our reconstruction is simple.
The detector measures the local speed distribution at a single point in the Galaxy, the position of the Earth (on galactic scales this is the same as that of the Sun; in the following we will mostly refer to the latter).
A particle with a given speed at the Sun has a given energy, and the faster it moves here, the farther out it can go [Fig.~\ref{fig:overview}(b)].
Thus, the fastest particles carry information about the halo far beyond the Sun's orbit~\cite{Lisanti2011,OHare2026}.
Under the assumption of a spherical, isotropic halo in equilibrium, how many particles of each energy are present at a given radius depends only on the depth of the gravitational potential there~\cite{Eddington1916,BinneyTremaine}.
The local DM density sets the overall number of particles.
The escape speed fixes the depth of the potential at the Sun, and elsewhere the potential is created by the DM itself and determined by Poisson's equation (we ignore ordinary matter outside the Sun's orbit for simplicity, but including it is in principle straightforward).
A halo is therefore consistent only if the density that follows from the measured distribution function (DF), i.e. the phase-space density as a function of energy, creates the very potential it was computed in.
This inverts the usual forward problem, in which a model of the halo is used to predict the local DF~\cite{Eddington1916,BinneyTremaine,Ullio2001,Chaudhury:2010hj,Catena2012,Bhattacharjee:2012xm,Fornasa:2013iaa,Lavalle2015,Green2017,Lacroix2018,Folsom2025}.
In this way we can solve for the halos from the locally measured speed distribution.
Figure~\ref{fig:overview} summarizes this logic.

In this picture, the Sun's orbit plays a special role.
It is natural to divide the halo into an inner halo, inside the Sun's orbit, and an outer halo, outside it.

A particle can only be found outside the Sun's orbit if it is less tightly bound than a particle at rest at the Sun.
Its energy therefore lies in the range measured there.
Thus, the outer halo depends on the local data, notably the speed distribution, whereas the inner halo enters only through its total mass.
That the outer halo leaves an imprint on local measurements is not new.
Notably, it has been shown that the high-speed tail\footnote{This tail has recently received renewed attention after an anomalous nuclear-recoil event in LZ, e.g.~\cite{LZ:2026axp,OHare2026}.} of the local distribution is shaped by how the density falls off in the outer halo~\cite{Lisanti2011}.

For the present purpose we argue that a halo of finite total mass requires a speed distribution that drops off sufficiently fast towards the escape speed.
Moreover, even under this condition, there can be multiple solutions or none at all, depending on the drop-off behavior and on the value of the local density at the Sun [see the inset of Fig.~\ref{fig:overview}(c)].%
\footnote{Such non-uniqueness is familiar from self-gravitating gas spheres in stellar physics~\cite{Chandrasekhar1939,Ebert1955,Bonnor1956,LyndenBell1968,Padmanabhan:1989gm,Chavanis:2001hd}.
In those problems the boundary conditions are, however, usually set at the center of the sphere and at a wall or surface enclosing it, whereas here they come from measurements at our own location, a point inside the halo.}
We show how a suitable solution may be selected by additional input data, such as the circular speed of the Solar System around the Galactic center.

Of course, any real measurement comes with uncertainties.
The speed distribution is reconstructed from a finite number of events, and the escape speed and the local density are only known with limited precision.
We therefore also briefly examine how such uncertainties affect the reconstructed halos.

The organization of the rest of the paper is as follows.
Section~\ref{sec:setup} sets up the reconstruction as a boundary-value problem and shows that the unmeasured part of the DF enters the outer halo only through the mass it adds inside the Sun's orbit.
Section~\ref{sec:powerlaw} treats a simple example, a power-law DF, for which we show how several halos can fit the same local data.
Section~\ref{sec:results} turns to three example DFs, describes the corresponding solutions and discusses what sets their number.
In Sec.~\ref{sec:telling}, we show how the circular speed can be used to select appropriate solutions.
In Sec.~\ref{sec:errors}, we examine how the reconstruction is affected by errors in the data.
We discuss our assumptions and conclude in Sec.~\ref{sec:discussion}.

\section{Setup}
\label{sec:setup}

In this section we detail the assumptions we make and explain how we do the reconstruction on a more technical level.

\subsection{Assumptions and notation}
\label{sec:notation}

Throughout this work we assume that the DM halo is spherical, isotropic and in equilibrium, and that outside the Sun's orbit DM is the only matter. 
Its DF $f$ then only depends on position and velocity through the energy. For the description we use the relative energy per unit mass 
\begin{equation}
  \varepsilon=\psi - \tfrac{1}{2} v^2 ,
  \label{eq:releps}
\end{equation}
where $\Phi$ is the gravitational potential and $\psi=-\Phi$ is the relative potential, which is positive and goes to zero far from the Galaxy. 
With this convention bound particles have $\varepsilon>0$, and more tightly bound particles have larger $\varepsilon$. 

We place the Sun  at $\Rz=8$ kpc from the Galactic center, and denote  the potential there by $\psiz$. 
A marginally bound particle at the position of the Sun moves at the  local escape speed $\vesc$ and has $\varepsilon = 0$,  such that 
\begin{equation}
	\psiz=\tfrac{1}{2} \vesc^2 .
  \label{eq:psi0}
\end{equation}
Throughout, we use $\vesc = 544$ km/s \cite{Smith2007}, consistent with the later estimate of Ref.~\cite{Piffl2014}. 
More recent estimates based on Gaia data range from about 485 to 580~km/s~\cite{Monari:2018ckf,Deason:2019tpl,Necib:2021vxr}, a spread that matters given the sensitivity to the escape speed found in Sec.~\ref{sec:errors}.
This and all other parameter values used in this paper are collected in Table~\ref{tab:params}. 

\bigskip

Moreover, as already mentioned in the introduction, even wave-like DM experiments suffer from a degeneracy between the DM coupling and its local density. For the present purposes we take this as an additional fixed input assumption with the value given in Table~\ref{tab:params}. For methods to disentangle them in the case of axions or axion-like particles, see, e.g., Refs.~\cite{Dandoy:2023zbi,Hoof:2024gfk}.
Astronomical estimates of the local DM density currently lie between about 0.3 and 0.6~GeV\,cm$^{-3}$~\cite{Read:2014qva,deSalas:2020hbh}, and Sec.~\ref{sec:density} shows how the solutions change across this range.

\begin{table}[t]
\centering
\caption{
	Parameter  values used throughout this work. 
	The first block is common to all three models, while the other blocks belong to the models of Sec.~\ref{sec:df}. 
	The local density, $\vesc$ and $v_0$ are those of the traditional standard halo model, as listed in Table~I of Ref.~\cite{Evans2019}, and $\Rz$ is rounded from Ref.~\cite{BlandHawthorn2016}. 
	For the NFW and Hernquist models, $r_s$, $a$ and $M_H$ follow from the local density and $\psiz$ (Sec.~\ref{sec:df}). 
	}
\label{tab:params}
\begin{tabular}{llc}
\hline
 & Parameter & Value \\
\hline
All models & $\Rz$ & $8$ kpc \\
 & $\vesc$ & $544$ km/s \\
 & $\rho(\Rz)$ & $0.30$ GeV\,cm$^{-3}$ \\
 & $G$ & $4.30091 \times 10^{-6}$ kpc\,(km/s)$^2\,\Msun^{-1}$ \\
\hline
Truncated Maxwellian & $v_0$ & $220$ km/s \\
 & $\epst$ & $\psiz/18$ \\
\hline
Truncated NFW & $R_T$ & $200$ kpc \\
 & $r_s$ & $47.3$ kpc \\
\hline
Hernquist & $a$ & $69.7$ kpc \\
 & $M_H$ & $2.67 \times 10^{12}\,\Msun$ \\
\hline
\end{tabular}
\end{table}

\subsection{What a detector can see}
\label{sec:observable}

A direct-detection experiment measures the DM as it passes 
through the detector, effectively sampling the speed distribution at a single point. 
These data are sufficient to recover part of the DF of an isotropic halo. 
In a haloscope~\cite{Sikivie1983}, an axion of mass $m_a$ converts into a photon whose frequency exceeds $\nu_a = m_a c^2/h$ by its kinetic energy divided by $h$. 
The onset of the signal line therefore gives the mass, and its shape gives the speed distribution relative to the detector~\cite{OHare2017,Foster2018}. 
A particle arriving with speed $v$ has $\varepsilon = \psiz - v^2/2$, so the measured speed distribution, 
\begin{equation}
  P(v)=\frac{4\pi v^2}{\rho(\Rz)}\, f\!\left(\psiz - \tfrac{1}{2} v^2\right) , \qquad 0<v<\vesc ,
  \label{eq:speeddist}
\end{equation}
normalized to unit integral, directly gives $f(\varepsilon)$ for $0<\varepsilon \leq \psiz$. 
Here $v$ is the speed in the rest frame of the Galaxy, i.e. we assume that the motion of the detector through the Galaxy has already been removed from the measured velocities. 
Under our assumptions, the velocity distribution is isotropic in this frame, which does not co-rotate with the Sun around the Galactic center.

The remainder of $f$, at $\varepsilon>\psiz$, is  unobservable at the Sun, because a particle with such an energy would have $v^2<0$ there, so its orbit stays inside $\Rz$ and it never enters the detector. 

However, the outer halo only requires  the measured part. 
A particle is confined to radii where its kinetic energy is positive, i.e. where $\psi(r) \geq \varepsilon$. 
Since the enclosed mass is positive the potential decreases outward and is below $\psiz$ everywhere outside the Sun's orbit, such that a particle with $\varepsilon>\psiz$ cannot reach those  radii. 
Every particle in the outer halo therefore has an energy the detector measures (see Fig.~\ref{fig:overview}(b)). 
This includes particles on orbits that never reach the Sun, for which $f$ is not measured directly but follows from the assumption of isotropy. 

The unmeasured part of $f$ enters in only one way, through the mass  it adds inside $\Rz$. 
From the outside, that mass acts as a point mass, and in the equations for $r>\Rz$ it only appears through the slope of the potential at the Sun, 
\begin{equation}
  \psi'(\Rz) = -\frac{G M(<\Rz)}{\Rz^2} ,
  \label{eq:bcslope}
\end{equation}
where $M( < r)$ is the total mass, dark and baryonic, within radius $r$. 
This slope is determined as part of the solution. 

\subsection{Density from the distribution function}
\label{sec:eddington}

For an isotropic DF the density is a function of the potential alone \cite{BinneyTremaine}, 
\begin{equation}
	\rho(\psi) = 4\pi \int_0^{\min(\psi,\,\psiz)} f(\varepsilon)\, \sqrt{2(\psi - \varepsilon)}\; d\varepsilon ,
  \label{eq:eddington}
\end{equation}
where the upper limit is at most $\psiz$, the end of the measured range of $f$. 
Since $\rho$ is linear  in $f$, the overall normalization of $f$ is fixed by the local density.  

Note that the upper  limit $\psiz$ only matters for  the trial halos of Sec.~\ref{sec:bvp} in which the potential rises above $\psiz$ outside the Sun's orbit, and never for  a solution with a positive enclosed mass (Sec.~\ref{sec:observable}). 

\subsection{Poisson's equation}
\label{sec:poisson}

With an expression for the density, the potential is determined by Poisson's equation,
\begin{equation}
  \psi''+\frac{2}{r}\, \psi'=-4\pi G \rho(\psi) .
  \label{eq:poisson}
\end{equation}
Since $\rho$ only depends on $r$ through $\psi$, this is a closed equation for $\psi(r)$. 
For a power-law density, $\rho \propto \psi^n$, it reduces to the Lane--Emden equation describing polytropic stars \cite{Chandrasekhar1939}, a case we use in Sec.~\ref{sec:powerlaw} to illustrate how the solutions behave. 

We solve Eq.~\eqref{eq:poisson} outside the Sun's orbit with one condition at each end, i.e. as a two-point boundary-value problem. 
At $\Rz$ the potential has to equal $\psiz$, which is fixed by the escape speed. 
Towards large radii the halo has to retain a finite total mass, so that $\psi \to G\Mtot/r$. 
This is a stronger requirement than $\psi \to 0$, since for $\rho \propto \psi^n$ with $n > 3$ there also exist solutions, such as $\psi \propto r^{-2/(n-1)}$ (Sec.~\ref{sec:pl_homology}), in which $\psi$ goes to zero while the enclosed mass grows without limit \cite{BinneyTremaine}. 

For $f \propto \varepsilon^p$ near $\varepsilon=0$ the density in the outer part of the halo goes as $\psi^{p+3/2}$, so this condition can only be met if $p > 3/2$, i.e. $n > 3$~\cite{Lisanti2011,Kochanek1996}. 
Near the escape speed, $\varepsilon \simeq \vesc(\vesc - v)$, so the speed distribution has to fall faster than $(\vesc - v)^{3/2}$.
Power laws of this form are actually used to estimate the escape speed from fast stars~\cite{Leonard1990,Smith2007,Piffl2014}.

\subsection{Shooting from outside in}
\label{sec:bvp}

We solve the boundary-value problem by shooting.
We guess the missing quantity at one  end, integrate, and test whether the solution satisfies the condition at the other end. 
We start far outside the halo, where the finite-mass condition fixes the solution up to a single number, the total mass, and test the potential at the Sun.%
\footnote{The solutions that are practically used in this paper are found this way. However, we have checked in all three models that we find the same physical solutions by shooting in the other direction (cf.~Sec.~\ref{sec:outward}).}
We start at a large radius $r_0$. There the potential is that of a point mass, $\psi=G\Mtot/r$, and we have 
\begin{equation}\label{eq:inwardstart}
	\psi(r_0)=\frac{\mu}{r_0} , \qquad \psi'(r_0)=-\frac{\mu}{r_0^2} , \qquad \mu=G\Mtot \,.
\end{equation}
We then integrate Eq.~\eqref{eq:poisson} inward to $\Rz$. 
For a halo that ends at an edge, which is true for the cases of the truncated Maxwellian and NFW models in Sec.~\ref{sec:df}, this start is  exact, as long as $r_0$ lies beyond the edge. 
For a halo without an edge, like the Hernquist model, whose density far out goes as $\rho \simeq C\psi^n$, the point mass is, however, only the leading term, and we add the next one, 
\begin{equation}
	\psi(r_0)=\frac{\mu}{r_0} - \frac{4\pi G C\mu^n}{(n-2)(n-3)}\, r_0^{2-n} , \qquad
	\psi'(r_0)=-\frac{\mu}{r_0^2}+\frac{4\pi G C\mu^n}{n-3}\, r_0^{1-n} \,.
  \label{eq:hqstart}
\end{equation}
Since the correction grows relative to the leading term as $\mu^{n-1} r_0^{3-n}$, we move $r_0$ outward with  the trial mass. 

A natural unit for the total mass is
\begin{equation}
    \psiz\Rz/G \approx 2.8 \times 10^{11}\,\Msun,
\end{equation} which is the mass that would produce the measured potential at the Sun if all of it were inside the Sun's orbit. 
Depending on the model, we scan $\Mtot$ on a logarithmic grid from well below this unit up to between ten and a few hundred times this unit. 
Each trial mass gives a value of $\psi(\Rz)$, and the solutions are the masses for which $\psi(\Rz)=\psiz$ (Fig.~\ref{fig:overview}(c)). 
The mass inside the Sun's orbit then follows from the slope at $\Rz$ via Eq.~\eqref{eq:bcslope}. 

Since $\psi(\Rz)$ turns out  to be a non-monotonic function of $\Mtot$ (cf.~Sec.~\ref{sec:powerlaw}), a search that stops at the first root would miss solutions, and we keep every root in the range we scan. 

Shooting places no condition on the sign of the mass producing the potential. 
We therefore discard every root with $M( < \Rz) < 0$, i.e. $\psi'(\Rz)>0$ by Eq.~\eqref{eq:bcslope}, which no spherical halo can have \cite{BinneyTremaine}.

\subsection{Shooting from inside out}
\label{sec:outward}

We also shoot the other way.
Starting at $\Rz$ with $\psi = \psiz$, we vary the slope at $\Rz$, i.e. the mass inside the Sun's orbit, and integrate outward. 
Here the mass inside the Sun's orbit is an input, so we only try positive values and no root has a negative mass inside the Sun's orbit.
Once the potential falls below the cutoff of a truncated $f$, the  density vanishes, the mass is constant, and $\psi=c_1 + c_2/r$, such that $c_1=\psi+r\psi'$ is constant and a finite halo needs $c_1 = 0$. 
We vary $M(<\Rz)$ until $c_1 = 0$. 
Note that $c_1$ is exactly constant only where the density vanishes.
The infinite-mass solution mentioned in Sec.~\ref{sec:poisson}, i.e. the singular solution of Eq.~\eqref{eq:singular} (Sec.~\ref{sec:pl_homology}), also has $c_1 = (1-\alpha)\,\psi_s \to 0$, so for a halo without an edge $c_1 \to 0$ far out does not by itself mean a finite mass.
For the truncated Maxwellian and NFW models, whose halos end at an edge, we can read off $c_1$ anywhere beyond the edge to select our solutions.
For the Hernquist model, which has no edge, we read it off far enough outside such that reading it off further out barely moves the roots, and we discard any root whose potential later reaches zero. 
In all three models the two methods return the same physical solutions. 
The $f$ of the truncated Maxwellian we write down directly, while for the NFW and Hernquist models it follows from an input halo by Eddington's formula (cf.~Sec.~\ref{sec:df}), and this input halo is among the solutions, as it must be. 

\section{Power-law distribution functions}
\label{sec:powerlaw}

To demonstrate our reconstruction method and to understand the origin of a varying number of solutions we first study a very simple example where 
we take a  DF that is a power of the energy, $f \propto \varepsilon^p$. In this situation every trial halo lies on a single curve (Sec.~\ref{sec:pl_homology}). 
While we stress that this is a simplistic model we note that the Hernquist model of Sec.~\ref{sec:df} behaves like such a power law for weakly bound particles, with $p=5/2$, and we therefore use this value as a test case. 

\subsection{The power-law halo}
\label{sec:pl_halo}

For $f \propto \varepsilon^p$, Eq.~\eqref{eq:eddington} yields
\begin{equation}\label{eq:plrho}
	\rho = C\psi^n , \qquad n = p + \tfrac{3}{2} ,
\end{equation}
where the constant $C$ is fixed by the local density, $\rho(\Rz)=C\psiz^n$, and a finite total mass requires $n > 3$ (Sec.~\ref{sec:poisson}). 
We use Eq.~\eqref{eq:plrho} at every potential value. 
Poisson's equation is then the Lane--Emden equation for a polytrope of index $n$, and we follow its classical analysis~\cite{Chandrasekhar1939}. 

We start with a light trial halo, i.e. one whose total mass is at most about the mass unit $\psiz\Rz/G$ of Sec.~\ref{sec:bvp}. Note that no actual solution is this light, since every solution is heavier than the mass unit (Eq.~\eqref{eq:psisplit} gives $\psi(\Rz) \le G\Mtot/\Rz$), but the shooting curve starts here.
The potential at the Sun is the sum of the contribution from the mass inside the Sun's orbit and of the shells outside it, 
\begin{equation}
  \psi(\Rz) = \frac{G M( < \Rz)}{\Rz} + \int_{\Rz}^{\infty} \frac{G\, dM}{r} ,
  \label{eq:psisplit}
\end{equation}
where $dM$ is the mass of the shell at radius $r$, so a shell outside the Sun's orbit adds less to the potential there than the same mass would add from inside. 
Since the potential at any radius is at most $G\Mtot/r$, the density outside the Sun's orbit is small for a light halo. As a consequence in this case nearly all of the mass is inside the Sun's orbit, and  the potential at the Sun rises as that of a point mass, $G\Mtot/\Rz$. 
A heavier halo on the other hand places more of its mass outside, where it adds less to the potential. 

\subsection{One curve for every total mass}
\label{sec:pl_homology}
We now turn to heavier halos, for which the potential at the Sun depends on how the mass outside the Sun's orbit is spread out. 
This is most easily followed through a property of Poisson's equation with the density of Eq.~\eqref{eq:plrho}. 
Its only constants are $G$ and $C$, which cannot be combined into a length. Therefore the solution is a power law,  
\begin{equation}
	\psi_s(r) = \psi_s(\Rz)\left(\frac{\Rz}{r}\right)^{\alpha} , \qquad \alpha = \frac{2}{n-1} ,
  \label{eq:singular}
\end{equation}
with $\psi_s(\Rz)^{n-1}=\alpha(1-\alpha)/(4\pi G C \Rz^2)$. 
This  is the singular solution of the Lane--Emden equation. 
Its density falls as $r^{-2-\alpha}$, i.e. more slowly than $r^{-3}$, so it is the solution of infinite mass mentioned in Sec.~\ref{sec:poisson}. 

\begin{figure}[t]
\centering
\includegraphics[width=\textwidth]{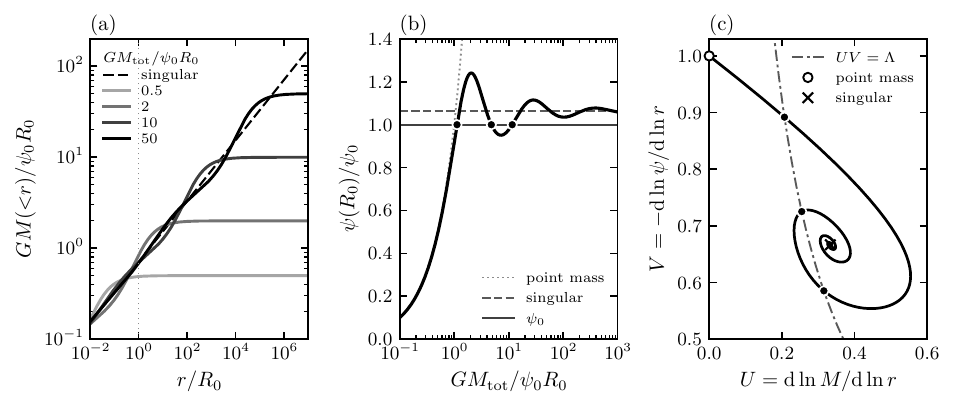}
\caption{
	The power-law halo, $\rho=C\psi^4$, at  the local density and escape speed of Table~\ref{tab:params}, with masses in units of $\psiz\Rz/G$. 
    (a) Enclosed  mass of four halos of different total mass (solid, darker for larger mass) and of the singular solution (dashed). 
    Each halo follows the singular solution well inside its size and levels off at its total mass outside it, with the Sun's orbit marked by the dotted line. 
	(b) The potential at the Sun against the trial total mass. 
    A light halo acts as a point mass (dotted), while heavier halos overshoot the potential of the singular solution (dashed) and oscillate about it with decreasing amplitude. 
	The dots mark the three halos that reproduce the measured potential, $\psi(\Rz)=\psiz$. 
    (c) The same halos in the plane of the logarithmic slopes of Eq.~\eqref{eq:UV}. 
    Every halo is a point on one path (solid), which starts at  the point mass (open circle) and spirals into the singular solution (cross), with heavier halos further along it. 
    The halos that fit the local data lie on the hyperbola $UV=\Lambda$ of Eq.~\eqref{eq:Lambda} (dash-dotted), where $V$ sets the circular speed at the Sun, and the dots are the three halos of (b). 
	}
\label{fig:powerlaw}
\end{figure}

For the same reason, stretching a solution in radius and rescaling its potential yields another solution, i.e. the solutions are self-similar (in the theory of polytropes this is called homology), such that halos of different total mass are stretched copies of one halo. 
We measure  the size of a halo by the radius $r_M$ at which the point-mass potential $G\Mtot/r$ equals $\psi_s$. 
It grows as $\Mtot^{(n-1)/(n-3)}$, which for $n=4$ means a thousand times the size for ten times the mass. 
In Fig.~\ref{fig:powerlaw}(a) we see that each halo follows the enclosed mass of the singular solution  well inside $r_M$, and levels off at its own total mass outside of it. 

Every halo of a given index has an identical shape, and hence we can describe it using invariants that do not change under stretching of the halo. 
Two such invariants are the logarithmic slopes of the enclosed mass and of the potential, 
\begin{equation}
  U = \frac{d\ln M}{d\ln r} = \frac{4\pi r^3\rho}{M(<r)} , \qquad
	V=-\frac{d\ln\psi}{d\ln r}=\frac{G M(<r)}{r\psi} .
  \label{eq:UV}
\end{equation}
Up to a normalization, they are equivalent to the homology invariants of the classical theory of polytropes~\cite{Milne1932,Chandrasekhar1939}. 
If we plug in the power-law density of Eq.~\eqref{eq:plrho}, Poisson's equation gives us 
\begin{equation}\label{eq:UVflow}
  \frac{dU}{d\ln r} = U\,(3 - nV - U) , \qquad
	\frac{dV}{d\ln r} = V\,(U + V - 1) ,
\end{equation}
which, as we can see, contains neither $G$, $C$ nor any radius. 
Therefore, each halo traces a path in the plane of $U$ and $V$, and by homology all halos of a particular index follow the same path. 
Far outside its  size a halo is a point mass, at $(U, V)=(0, 1)$, and for $3 < n < 5$ its path approaches the singular solution going inward, which sits at the fixed point $(1-\alpha, \alpha)$. 
We place each halo on the path by  its values of $U$ and $V$ at the Sun, and since the Sun lies deeper inside a heavier halo, heavier halos lie further along the path. 

The local data are a curve in the same plane, fixed by Eq.~\eqref{eq:UV}, $UV=4\pi G\rho r^2/\psi$, so a halo that reproduces the local density and potential has, at the Sun, 
\begin{equation}
  UV = \Lambda \equiv \frac{4\pi G\rho(\Rz)\Rz^2}{\psiz} .
  \label{eq:Lambda}
\end{equation}
The number $\Lambda$ compares the potential that the local density would produce across a region the size  of the Sun's orbit with the potential at the Sun, and is about $0.18$ for  the values of Table~\ref{tab:params}. 
Since $\rho=C\psi^n$, the product $UV$ at the Sun grows with the potential there. 
The potential at the Sun as a function of the trial total mass is thus $\psi(\Rz)/\psiz=(UV/\Lambda)^{1/(n-1)}$ read along the path. We call this the shooting curve.
The halos that fit the local data are hence the points where one path, fixed by $n$, crosses one hyperbola, fixed by $\Lambda$, as shown for $n=4$ in Fig.~\ref{fig:powerlaw}(c). 

\subsection{A spiral about the singular solution}
\label{sec:pl_spiral}

Next, we follow the path inward for $n = 4$. 
It overshoots the fixed point and circles it, cf.~Fig.~\ref{fig:powerlaw}(c). Whether it does circle and how often depends on the index. 

Near the fixed point, Eq.~\eqref{eq:UVflow} is the equation of a linear oscillator with damping $(5-n)/(n-1)$. 
This leads to two properties of the path, both again known from the theory of polytropes \cite{Chandrasekhar1939}: 
\begin{itemize}
\item \textbf{Oscillation.} The path spirals  into the fixed point for $n>n_{*}=(11 + 8\sqrt{2})/7 \approx 3.19$. For $3<n<n_{*}$ it approaches the fixed point without circling it.
\item \textbf{A change at $n = 5$.} For $3 < n < 5$ the fixed point attracts the path going inward. At $n=5$, the Plummer model, the path is the straight line $U=3(1 - V)$ from the point mass to the center of a uniform core at $(3, 0)$, so the potential at the Sun rises and falls back to zero as the total mass grows \cite{BinneyTremaine}. For $n>5$ the fixed point repels  the path, which reaches $V = 0$, where the enclosed mass changes sign, after a single maximum of $UV$.
\end{itemize}

\subsection{Counting the halos and telling them apart}
\label{sec:pl_count}

It turns out that for $n_{*}<n<5$ we can count the halos just by looking at the path. 
Starting from the point mass, $UV$ is zero, it then goes up to a maximum and down to a minimum, and after that it keeps oscillating about $\alpha(1-\alpha)$ (its value at the fixed point), each time by a smaller amount. 
The shooting curve in Fig.~\ref{fig:powerlaw}(b) does exactly the same thing. 
This means that a hyperbola with $\Lambda$ below the first minimum is crossed only once, a hyperbola between the first minimum and the first maximum at least twice, and a hyperbola close to $\alpha(1-\alpha)$ many times. 
In the case of $n=4$, with the values in Table~\ref{tab:params}, $\Lambda$ sits between the first minimum and $\alpha(1-\alpha)$, so we get three halos that fit the local data (see Figs.~\ref{fig:powerlaw}(b) and~\ref{fig:powerlaw}(c)). 

The interesting part is that these three halos have the same potential at the Sun, but not the same slope of the potential. 
In other words, they sit at different places on the hyperbola, and since $V$ at the Sun is $GM(<\Rz)/(\Rz\psiz)$, they also have different circular speeds at the Sun, namely 
\begin{equation}
  v_c^2(\Rz) = \frac{G M(<\Rz)}{\Rz} = V\psiz .
  \label{eq:plvc}
\end{equation}
Of course a solution is only physical if this mass is positive, i.e. $V>0$ at the Sun, which, for $n=4$, is the case for every crossing. 
If the local density goes up, the hyperbola moves outward and, at some point, two crossings merge where the hyperbola just touches the path. Once $\Lambda$ is above the largest value of $UV$ on the path, there is no halo left that fits. 
Near the fixed point $V$ goes to $\alpha$, so the heavier halos all have circular speeds close to $\vesc\sqrt{\alpha/2}$. 

\begin{figure}[tbp]
\centering
\includegraphics[width=\textwidth]{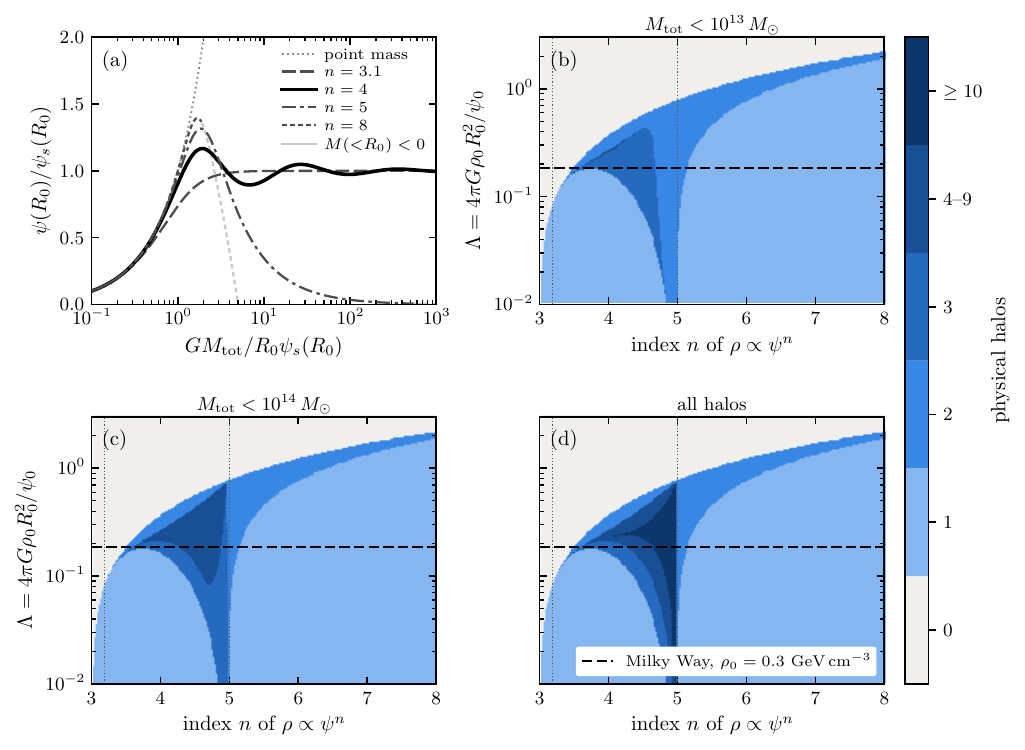}
\caption{
    Number of halos that fit the local data  for $f \propto \varepsilon^p$, which gives $\rho=C\psi^n$ with $n=p+3/2$. 
	(a) The potential at the Sun against the  trial total mass, both in units set by the singular solution $\psi_s$,  for $n=3.1$, $4$, $5$ and $8$. 
	For $n=3.1$ the curve rises to the singular value without overshooting it, for $n = 4$ it oscillates about it, and for $n=5$ and $8$ it returns to zero  after one maximum. 
    Faint curves indicate a negative mass inside the Sun's orbit. 
	(b)--(d) The number of halos with positive mass inside the Sun's orbit as a function of $n$ and $\Lambda$ of  Eq.~\eqref{eq:Lambda}, counting halos lighter than $10^{13}\,\Msun$ (b) and $10^{14}\,\Msun$ (c),  and all halos (d), for the escape speed and $\Rz$ of Table~\ref{tab:params}. 
    No halo fits above the colored region. 
    The dotted lines mark $n=n_{*}$ and $n=5$, and the dashed line shows $\Lambda$ for the local density of Table~\ref{tab:params}. 
	The mass limit only changes the count  for $n_{*}<n<5$,  where the additional halos are heavy. 
    }
\label{fig:atlas}
\end{figure}

For other indices we can do the same counting. 
Fig.~\ref{fig:atlas}(a) has one shooting curve for each regime, and Figs.~\ref{fig:atlas}(b) to \ref{fig:atlas}(d) give the number of physical halos as a function of $n$ and $\Lambda$. 
For $n_{*}<n<5$ this number has no upper limit as $\Lambda$ gets close to $\alpha(1-\alpha)$ (here the hyperbola goes right through the fixed point), and it also goes up very fast as $n$ gets close to $5$.
If we compare the three panels, though, the extra halos turn out to be heavy ones. 
For $n>5$ there are at most two roots \cite{Chandrasekhar1939}, and for our value of $\Lambda$ (Table~\ref{tab:params}) the heavier of the two has a negative mass inside the Sun's orbit, unless $n$ is close to $5$. 
And finally, for $n$ just above $3$ even the largest value of $UV$ on the path is below $\Lambda$, so there is no halo that fits. 

In summary, for a power-law DF the number of outer halos that fit the local data is set by $n$ and $\Lambda$ alone, and for $n_{*}<n<5$ it can be arbitrarily large. 
The three models of Sec.~\ref{sec:df} are not power laws, but each has a local index, $n = d\ln\rho/d\ln\psi$, that changes along the halo, which we compare with the power law in Sec.~\ref{sec:count}. 

\section{Semi-realistic distribution functions}
\label{sec:results}

In this section, we turn to three example DFs that are not power laws. 
Each model admits one solution with most of its mass inside the Sun's orbit, which we call the compact solution, and at  least one with most of its mass outside, which we call extended. 

\subsection{Three model halos}
\label{sec:df}

\begin{figure}[t]
\centering
\includegraphics[width=\textwidth]{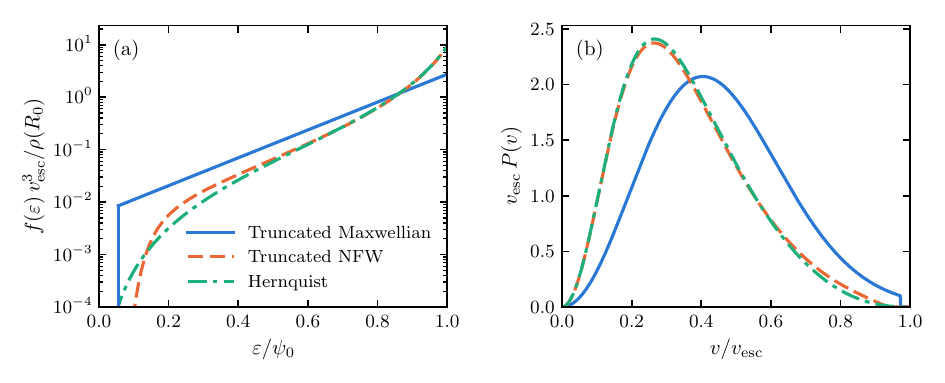}
\caption{
	(a) The three model DFs, normalized to the same local density. 
    (b) The speed distributions they predict at the Sun, Eq.~\eqref{eq:speeddist}. 
    The truncated Maxwellian is cut off below $\epst$, which removes particles faster than about 529 km/s, while  the other two go to zero smoothly for weakly bound particles. 
	The NFW and Hernquist distributions are close over most of the range and part at small $\varepsilon$, where the taper of the NFW halo makes $f$ fall faster. 
    }
\label{fig:dfs}
\end{figure}

Since $f$ has yet to be measured, we  use three model DFs as benchmark cases. 
We choose them such that they differ in how $f$ behaves for the most weakly bound particles, $\varepsilon \to 0$, which  are the fastest particles at the detector and the ones that populate the far outer halo. 
All three are normalized to the same local density (Table~\ref{tab:params}), and are shown together with the speed distributions a detector would record in Fig.~\ref{fig:dfs}. 

For an isotropic halo with a given density profile, inverting Eq.~\eqref{eq:eddington} yields Eddington's  formula \cite{Eddington1916,BinneyTremaine}, 
\begin{equation}
  f(\varepsilon) = \frac{1}{\sqrt{8}\,\pi^2}\, \frac{d}{d\varepsilon} \int_0^{\varepsilon} \frac{d\rho}{d\psi}\, \frac{d\psi}{\sqrt{\varepsilon - \psi}} ,
  \label{eq:inversion}
\end{equation}
where $\rho$ is written as a  function of the potential of the given profile. 
The profile only has an isotropic  DF if this $f$ is non-negative everywhere.
We give $f$ directly for the truncated Maxwellian, and use Eq.~\eqref{eq:inversion} for the NFW and  Hernquist models. 
For the latter two, the halo we start from, which we call the input halo, has to be among the solutions we find. 
We stress that all three models are test cases rather than fully realistic models of the Milky Way. 

\paragraph{Truncated Maxwellian.} The first model is the standard halo model~\cite{Evans2019} with its high-velocity tail removed, which corresponds to the DF of Woolley's truncated isothermal models \cite{Woolley1954}, 
\begin{equation}\label{eq:df}
  f(\varepsilon)=
  \begin{cases}
    A \exp\!\left[ -2(\psiz - \varepsilon)/v_0^2 \right], & \epst < \varepsilon < \psiz, \\[2pt]
	0, & \text{otherwise}.
  \end{cases}
\end{equation}
At the Sun this is just the familiar Maxwellian speed distribution, $P(v) \propto v^2 \exp(-v^2/v_0^2)$, and the constant $A$ is fixed by the local density. 
The cutoff at $\epst$ takes out the fastest particles, namely the ones within a few percent of the escape speed. 

It turns out that this small change at the detector has a big effect far away from it. 
Since $f=0$ below $\epst$, the halo ends where the potential drops to $\epst$, and outside of it there is empty space. This edge sits at the tidal radius of King-type models \cite{King:1966fn,BinneyTremaine}, 
\begin{equation}
	\redge=\frac{G\Mtot}{\epst} ,
  \label{eq:redge}
\end{equation}
which means that in this model the mass of the halo also fixes its size. 

\paragraph{Truncated NFW.} For the second model we start from a density profile instead. 
We take the NFW profile \cite{Navarro1996} found in cosmological simulations, and add a Gaussian taper at radius $R_T$ to keep the total mass finite, 
\begin{equation}
	\rho(r)=\rho_s\, \frac{\exp\!\left[ -(r/R_T)^2 \right]}{(r/r_s)\,(1+r/r_s)^2} .
  \label{eq:nfw}
\end{equation}
Fixing the local density and $\psiz$ to the same values as above gives us the normalization $\rho_s$, but two possible values of the scale radius. 
We take the larger one, for which most of the potential at the Sun comes from mass outside the Sun's orbit. 
If we evaluate Eq.~\eqref{eq:inversion} numerically for this halo we get a positive $f$, and we only keep its values at $\varepsilon \leq \psiz$, i.e. the part a detector would actually measure. 
We tabulate it down to the potential of the input halo at $8R_T$ (about $0.03\,\psiz$) and set $f = 0$ below that, so that the trial halos of this model end at an edge too. 
This $f$ falls faster than any power of $\varepsilon$ for weakly bound particles and is already tiny at the cut, so the density fades out before the edge, rather than ending abruptly as it does for the truncated Maxwellian. 
Note that the taper radius here plays the role of $\epst$ in the Maxwellian, as it is an assumption, and it is what makes the mass finite. 

\paragraph{Hernquist.} The third model is untruncated. 
The Hernquist profile \cite{Hernquist1990}, 
\begin{equation}\label{eq:hernquist}
  \rho(r) = \frac{M_H\, a}{2\pi\, r\, (r + a)^3} , \qquad \psi(r) = \frac{G M_H}{r + a} ,
\end{equation}
falls off as $r^{-4}$ at large radius and therefore has a finite mass $M_H$. For this profile, Eq.~\eqref{eq:inversion} can be evaluated in closed form \cite{Hernquist1990}. 
As before, we fix $M_H$ and $a$ from the local density and $\psiz$. Here, too, we get two possible values of $a$ and, again, we use the larger one. 
As for the NFW model, we keep $f$ at $\varepsilon \leq \psiz$. 
For weakly  bound particles it vanishes as $\varepsilon^{5/2}$, so that far out the density falls as $\psi^4$, which is the  case $n=4$ of Sec.~\ref{sec:powerlaw}. 

\begin{figure}[t]
\centering
\includegraphics[width=\textwidth]{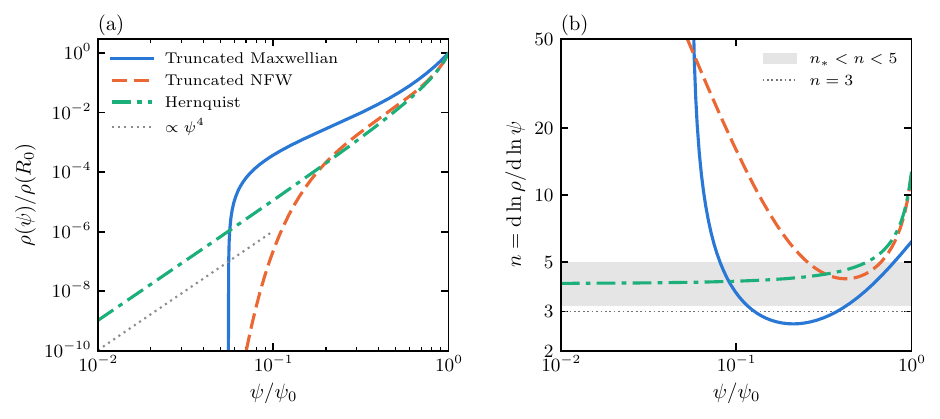}
\caption{
    Dependence of the density  on the potential outside the Sun's orbit for the three models of Fig.~\ref{fig:dfs}. We note that small potential values correspond to large radii.
	(a) The density from Eq.~\eqref{eq:eddington} over the range $0<\psi \leq \psiz$ that occurs outside the Sun's orbit. 
	The Maxwellian density  is zero below $\epst$ and switches on as $(\psi - \epst)^{3/2}$, the Hernquist density approaches $\rho \propto \psi^4$ (dotted), and the NFW density falls  faster than any power of $\psi$. 
	(b)~Its logarithmic slope, i.e. the local index $n$. 
    The shaded band marks $n_{*} < n < 5$, where a power-law halo oscillates about the singular solution (Sec.~\ref{sec:powerlaw}), and the dotted line marks $n=3$, below which a power law has no halo of finite mass. 
    }
\label{fig:rhopsi}
\end{figure}

Figure~\ref{fig:rhopsi}(b) shows the  logarithmic slope of each curve, the local index $n = d\ln\rho/d\ln\psi$, which plays the role of the index of  Sec.~\ref{sec:powerlaw}. 
We will see in Sec.~\ref{sec:count} that the number of solutions follows it. 

\subsection{The potential at the Sun}
\label{sec:curve}

\begin{figure}[t]
\centering
\includegraphics[width=0.62\textwidth]{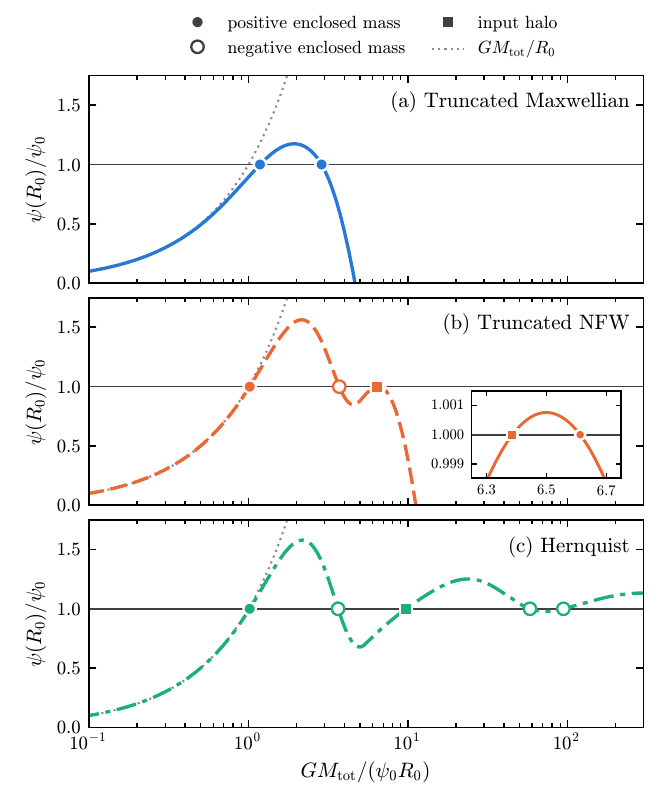}
\caption{
	The potential at the Sun, $\psi(\Rz)$, from the inward integration of Sec.~\ref{sec:bvp} in units of $\psiz$, shown against the trial total mass in units of $\psiz\Rz/G$. 
	A solution is a crossing of the horizontal line at $\psiz$. 
    Filled circles are roots with a positive mass inside the Sun's orbit, and open circles roots with a negative mass inside the Sun's orbit, which we discard. 
    Squares mark the input halo, and the dotted line is the  potential $G\Mtot/\Rz$ of a point  mass. 
	The inset in (b) enlarges the two roots near the input halo of the NFW model. 
	All curves use the parameter values of Table~\ref{tab:params}. 
    }
\label{fig:shooting}
\end{figure}

In Fig.~\ref{fig:shooting} we show the potential  at the Sun from the inward integration of Sec.~\ref{sec:bvp} against the trial total mass in units of $\psiz\Rz/G$, where a solution is a crossing of $\psiz$. 

All three curves rise along the potential of a point mass, $G\Mtot/\Rz$, and then turn over, as for  the power law (Sec.~\ref{sec:pl_halo}). 
In all three models the measured $\psiz$ lies below the first maximum, such that it is reached at more than one total mass. 
Interestingly, a rise and fall of this kind, at fixed mass, energy and radius rather than local data, was found by Lynden-Bell and Wood for Woolley's models and for isothermal spheres in a box~\cite{LyndenBell1968}. 

Beyond the first maximum the three curves differ. 
For the truncated Maxwellian the curve falls steadily beyond its maximum, so it crosses $\psiz$ twice in all, once on each side of the maximum. 
For the NFW model the curve has  a second maximum that only just exceeds $\psiz$, so it crosses $\psiz$ twice in close succession, namely at the input halo and at a slightly heavier halo, see the  inset of Fig.~\ref{fig:shooting}(b). 
For the Hernquist model on the other hand the curve keeps oscillating as the mass grows, much like for the power law with $n=4$, and crosses $\psiz$ several times over  the range we scan. 
We return to the origin of these differences in Sec.~\ref{sec:count}. 

Roots with a negative mass inside the Sun's orbit (open circles in Fig.~\ref{fig:shooting}, Table~\ref{tab:solutions}) only occur in the NFW and Hernquist models, and are discarded (cf.~Sec.~\ref{sec:bvp}). 

\subsection{The compact and the extended solutions}
\label{sec:solutions}

\begin{figure}[tbp]
\centering
\includegraphics[width=\textwidth]{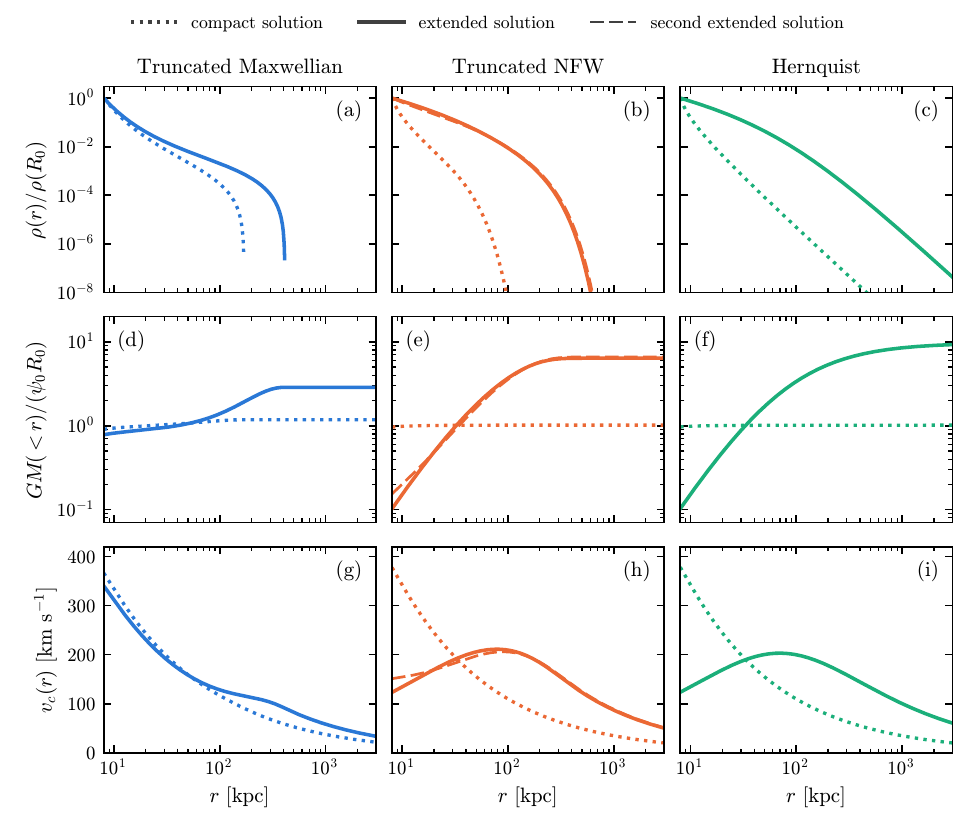}
\caption{
    The solutions as halos, with each column showing one model. 
	Top to  bottom, we show the density in units of the local density (a)--(c), the enclosed mass in units of $\psiz\Rz/G$ (d)--(f), and the circular speed (g)--(i). 
	The compact solution is dotted, the extended solution solid, which for the NFW and Hernquist models is the input halo, and the second extended solution of the NFW model dashed. 
    All solutions of one model have the same speed distribution, local density and escape speed, with parameter values as in Table~\ref{tab:params}. 
    }
\label{fig:solutions}
\end{figure}

Let us now discuss the shapes of the halos of the different solutions.
Table~\ref{tab:solutions} lists every root of Fig.~\ref{fig:shooting}, and those with a positive enclosed mass are shown in Fig.~\ref{fig:solutions}. 

\begin{table}[t]
\centering
\caption{
	Roots  of $\psi(\Rz) = \psiz$ for the three models at the parameter values of Table~\ref{tab:params}, in order of total mass. 
	The circular speed at the Sun is given by $v_c^2(\Rz) = G M( < \Rz)/\Rz$, and roots with a negative mass inside the Sun's orbit are discarded. 
    }
\label{tab:solutions}
\small
\begin{tabular}{lccccl}
\hline
Model & $\dfrac{G\Mtot}{\psiz\Rz}$ & $\Mtot$ [$\Msun$] & $\dfrac{M(<\Rz)}{\Mtot}$ & $v_c(\Rz)$ [km/s] & Solution \\[4pt]
\hline
Truncated & $1.18$ & $3.25 \times 10^{11}$ & $0.77$ & $366$ & compact \\
Maxwellian & $2.87$ & $7.90 \times 10^{11}$ & $0.27$ & $340$ & extended \\
\hline
Truncated & $1.02$ & $2.80 \times 10^{11}$ & $0.95$ & $378$ & compact \\
NFW & $3.71$ & $1.02 \times 10^{12}$ & $-0.11$ & -- & discarded \\
 & $6.39$ & $1.76 \times 10^{12}$ & $0.016$ & $123$ & extended (input halo) \\
 & $6.61$ & $1.82 \times 10^{12}$ & $0.023$ & $151$ & extended \\
\hline
Hernquist & $1.02$ & $2.80 \times 10^{11}$ & $0.95$ & $378$ & compact \\
 & $3.64$ & $1.00 \times 10^{12}$ & $-0.13$ & -- & discarded \\
 & $9.71$ & $2.67 \times 10^{12}$ & $0.011$ & $123$ & extended (input halo) \\
 & $58.2$ & $1.60 \times 10^{13}$ & $-0.004$ & -- & discarded \\
 & $94.4$ & $2.60 \times 10^{13}$ & $-0.002$ & -- & discarded \\
\hline
\end{tabular}
\end{table}

In each model the lightest solution is  the compact one, at the first crossing in Fig.~\ref{fig:shooting}, where the curve still follows the point-mass line. 
Most of its mass lies inside the Sun's orbit. 

The other solutions with a positive enclosed mass are extended, with a larger total mass (Table~\ref{tab:solutions}). 
For the NFW and Hernquist models the input halo is among them, as it must be (Sec.~\ref{sec:df}). 
The NFW model has a second extended solution that is slightly heavier than the input halo, and the two merge when the local density  is raised slightly (Sec.~\ref{sec:density}). 

The densities of the solutions agree at the Sun and separate outward [Figs.~\ref{fig:solutions}(a)--\ref{fig:solutions}(c)]. 
Far outside the Sun's orbit the extended solution is the denser one, by a wider margin for the NFW and Hernquist models than for the truncated Maxwellian, whose two halos end at edges in the ratio of their total masses by Eq.~\eqref{eq:redge}. 
Since the compact solution has more mass inside the Sun's orbit and less in total, the enclosed masses of the compact and an extended solution cross at a few tens of kiloparsecs in all three models [Figs.~\ref{fig:solutions}(d)--\ref{fig:solutions}(f)]. 
The circular speed of the compact solution falls outward from the Sun, nearly as for a point mass, whereas for the extended solutions of the NFW and Hernquist models it first rises [Figs.~\ref{fig:solutions}(g)--\ref{fig:solutions}(i)]. 

\subsection{Dependence on the local density}
\label{sec:density}

\begin{figure}[tbp]
\centering
\includegraphics[width=\textwidth]{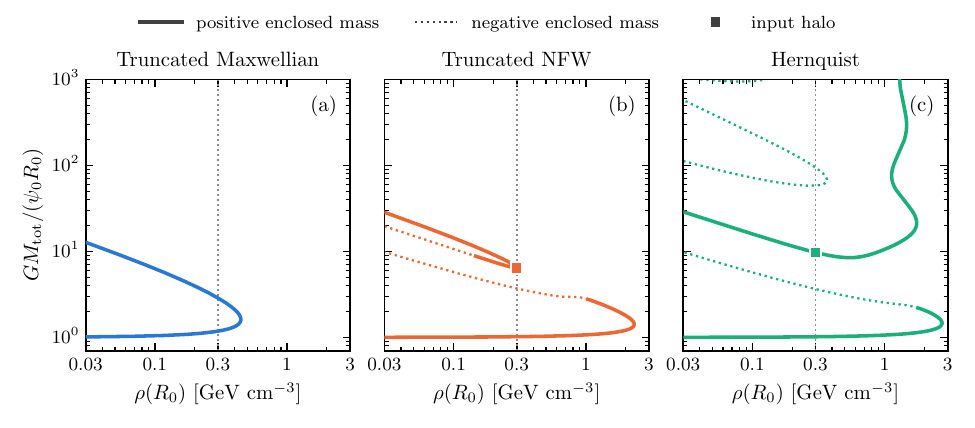}
\caption{
    Dependence of the solutions on the local density, with the shape of the DF held fixed. 
	Each curve is the total mass of a root in units of $\psiz\Rz/G$, shown against the local density from 0.03 to 3 GeV\,cm$^{-3}$, both on logarithmic scales. 
    Two solutions merge where a curve  turns back. 
	Solid curves have a positive mass inside the Sun's orbit and dotted curves a negative one. 
    Squares mark the input halo, which is only a solution at the local density of Table~\ref{tab:params},  indicated by the vertical line. 
	}
\label{fig:density}
\end{figure}

Next, we vary the local density with the shape of $f$ held  fixed. This simply multiplies $f$ by a constant since the density is linear in $f$ (Sec.~\ref{sec:eddington}). 
Figure~\ref{fig:density} shows the total mass of every root as a function of the local density. 

A higher local density makes the halo outside the Sun's orbit denser at a given potential. In all three models we find that it lowers the first maximum of the shooting curve. 
For the truncated Maxwellian the two solutions merge where this maximum falls to $\psiz$,  i.e. where the curve of Fig.~\ref{fig:density}(a) turns back, and above this density we find no solution. 
This already happens within the range of current estimates of the local density (Sec.~\ref{sec:notation}).
The other two models only reach this bound at several times the density of Table~\ref{tab:params}, where their compact solution merges with the next, heavier root [Figs.~\ref{fig:density}(b) and~\ref{fig:density}(c)]. 

For the NFW model the compact solution exists up to that bound. 
The two extended solutions merge only slightly above the density at which the input halo was constructed [Fig.~\ref{fig:density}(b)]. 
This closeness depends on the parameters, and for other calibrations the two merge further above the calibration density, or the input halo is the only extended solution.\footnote{We rebuilt the NFW halo at three other calibration densities between 0.25 and 0.50~GeV\,cm$^{-3}$, and with taper radii of 150 and 300~kpc. The pair then merges at least 6\% above the calibration density, except at 0.40 and 0.50~GeV\,cm$^{-3}$, where the input halo is the only extended solution.} 
At the lowest densities the lighter extended solution has a negative mass inside the Sun's orbit. 

For the Hernquist model the compact solution also exists up to that bound, and at the density of Table~\ref{tab:params} the roots other than the compact and the extended solution have a negative mass inside the Sun's orbit. 
The curve through the input halo only reaches part of the way to that bound. 
Well above the density of Table~\ref{tab:params} it turns back and winds inward, much like the power-law path spirals about the singular solution (Sec.~\ref{sec:pl_spiral}),  such that there the model has several extended solutions [Fig.~\ref{fig:density}(c)]. 

The number of solutions therefore only changes with the local density where two solutions merge or where the mass inside the Sun's orbit changes sign. 

\subsection{What sets the number of solutions}
\label{sec:count}

Why do the three models have different numbers of solutions, even though their shooting curves start in a very similar way? 
The answer lies in the local index as shown in  Fig.~\ref{fig:rhopsi}(b). 
Where the index is nearly constant over a wide range of radii, a halo behaves like the power-law halo of that index and, for $n_{*}<n<5$, the  shooting curve oscillates (Sec.~\ref{sec:pl_spiral}). 
Each maximum above $\psiz$ or minimum below it then adds two  roots. 
At the Sun the index of all three models lies above 5, where a power-law halo with the local density and escape speed of Table~\ref{tab:params} only has the compact solution (Fig.~\ref{fig:atlas}), suggesting that the extended solutions come from the smaller index further out. 
However, one half-turn of the power-law spiral spans a factor of about fifty in radius for $n = 4$ \cite{Chandrasekhar1939}, and over such a range the index of the truncated Maxwellian and NFW models changes by  a large factor, so for these two models the comparison is only qualitative. 

For the truncated Maxwellian the density vanishes below $\epst$ and rises above it as $(\psi - \epst)^{3/2}$, which is not a power of $\psi$, so the halo ends at an edge and has no scale-free region far out. 
In addition, its index lies below $n_{*}$ over a wide range of potentials outside the Sun's orbit. 

For the NFW model  the index stays above $n_{*}$ outside the Sun's orbit. 
It dips to about 4 between the Sun's orbit and the taper radius, and rises without limit where the taper of Eq.~\eqref{eq:nfw} sets in. 
The shooting curve has a second maximum that only slightly exceeds $\psiz$, cf.~Fig.~\ref{fig:shooting}(b), consistent with a short stretch of the halo in the oscillating range. 
The height of this maximum depends on the taper, which is not determined by the local data. 

For the Hernquist model the index tends to 4 at small potentials, so a heavy halo lies mostly where $\rho \propto \psi^4$. 
Its shooting curve oscillates without end, with late maxima and minima spaced and damped as for the power law with $n=4$ (Sec.~\ref{sec:pl_spiral}). 
The oscillation is centered on the potential at the Sun of the singular solution of the far  halo, continued inward through the full density of Eq.~\eqref{eq:eddington}. 
Because this potential is higher than $\psiz$, the curve crosses $\psiz$ one last time right after its second dip and never again, so Table~\ref{tab:solutions} lists every root this model has.

So in these three models, how many solutions we get follows the index of the weakly bound part of $f$, which is the part that builds the far outer halo.

\section{Telling the solutions apart}
\label{sec:telling}

All solutions of one model have the same potential at the Sun. However, they differ in the slope and accordingly have different masses inside the Sun's orbit, cf.~Sec.~\ref{sec:pl_count}. In consequence they also have different circular speeds at the Sun, $v_c^2(\Rz)=G M(<\Rz)/\Rz$.
If we know the circular speed as well, we know both the value and the slope of the potential at $\Rz$. Then Eq.~\eqref{eq:poisson} has just one solution, for which a finite total mass is a check on the measured $f$ rather than a condition. 
The circular speed can be inferred from astronomical measurements.
It may also be possible to obtain it directly from wave-like DM experiments, even from discovery setups without a dedicated directional capability~\cite{OHare2017,Foster2018}.
Such experiments, however, measure the velocity of the Sun relative to the DM halo.
This equals the circular speed only up to the peculiar motion of the Sun, about 12~km/s in the direction of rotation~\cite{Schoenrich:2009bx}, and only if the halo does not rotate.
Also, note that the relation $v_c^2(\Rz)=G M(<\Rz)/\Rz$, like Eq.~\eqref{eq:bcslope}, assumes that the mass inside the Sun's orbit is spherically distributed.
For the Milky Way, whose disk contributes to this mass, it therefore holds only approximately~\cite{BinneyTremaine}.

\begin{figure}[tbp]
\centering
\includegraphics[width=\textwidth]{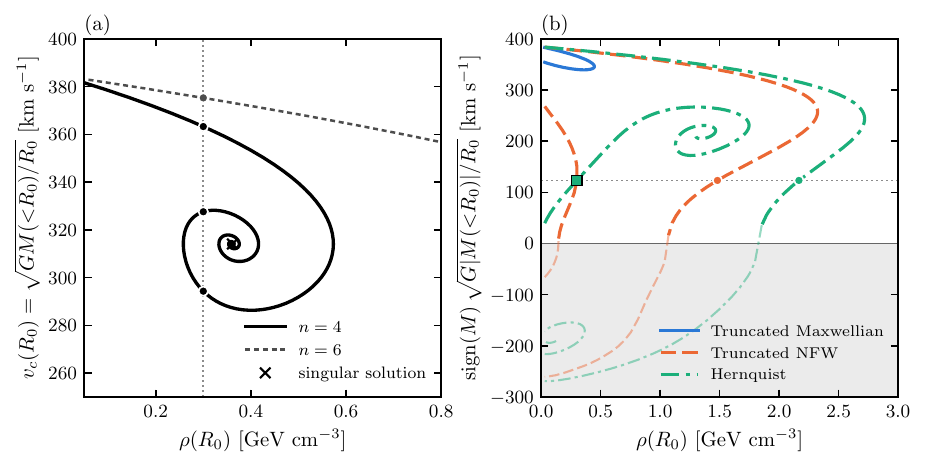}
\caption{
	The solutions in the plane of the local density and the circular speed at the Sun, with the shape of $f$ held fixed. 
    (a) The power-law halo for $n=4$ and 6,  where each curve is the set of all halos of one index, which for $n=4$ spirals into the singular solution (cross). 
	The dotted line marks the local density of Table~\ref{tab:params}, and the dots the halos that fit there. 
	(b) The three models over a wider range of local density. 
    Here the vertical axis carries the sign of the mass inside the Sun's orbit, $\mathrm{sign}(M)\,[G|M(<\Rz)|/\Rz]^{1/2}$, which is the circular speed where that mass is positive. 
	In the gray band the mass inside the Sun's  orbit is negative and the curves are drawn faint. 
    The dotted line is the circular speed of the NFW and Hernquist input halos (square), and the dots are the other solutions with that  circular speed. 
	}
\label{fig:vc}
\end{figure}

In Fig.~\ref{fig:vc} we plot the solutions against the local density and the circular speed, keeping the shape of $f$ the same.
For any one local density, each solution is a point at its own circular speed.
For the power law with $n=4$, Fig.~\ref{fig:vc}(a), the three halos that fit at the local density of Table~\ref{tab:params} are tens of km/s apart. 
For the three models, see Fig.~\ref{fig:vc}(b), no other solution has the circular speed of the NFW and Hernquist input halos at that density, and the other solutions with that speed require a local density several times higher. 
Of course, we also see that none of the solutions in Table~\ref{tab:solutions} has a circular speed close to the measured value of about 230~km/s~\cite{Eilers:2019gqs}.
But this is no contradiction, since our three models are test cases that were not tuned to reproduce it.
For a measured $f$, however, a circular speed that matches none of the solutions would signal a potential inconsistency or a failure of our assumptions.

In every model the compact solution has the highest circular speed. 
Every physical  solution has $v_c^2(\Rz) \leq \psiz$.
This follows from Eq.~\eqref{eq:psisplit}, with equality only if there is no mass outside the Sun's orbit.
Since the measured circular speed lies well below $\vesc/\sqrt{2} \approx 385$~km/s, the Galaxy must have mass outside the Sun's orbit, as pointed out in Ref.~\cite{Smith2007}.
The compact solution has most of its mass inside the Sun's orbit and comes close to saturating this bound, $v_c \simeq \vesc/\sqrt{2}$, such that its circular speed is mostly set by the escape speed. 

Two solutions have very similar circular speeds near a fold, where they merge as the local density changes (Sec.~\ref{sec:density}). 
There the shooting curve has a maximum close to $\psiz$, so the two roots and their masses inside the Sun's orbit separate as the square root of the distance from the fold. 
Similarly, the heavy halos of a  power law with $n$ close to 5 have similar circular speeds, since they crowd  toward a common value (Sec.~\ref{sec:pl_count}). 

In summary the solutions of one model are set apart by the circular  speed at the Sun. 

\section{Uncertainties}
\label{sec:errors}

\begin{figure}[tbp]
\centering
\includegraphics[width=\textwidth]{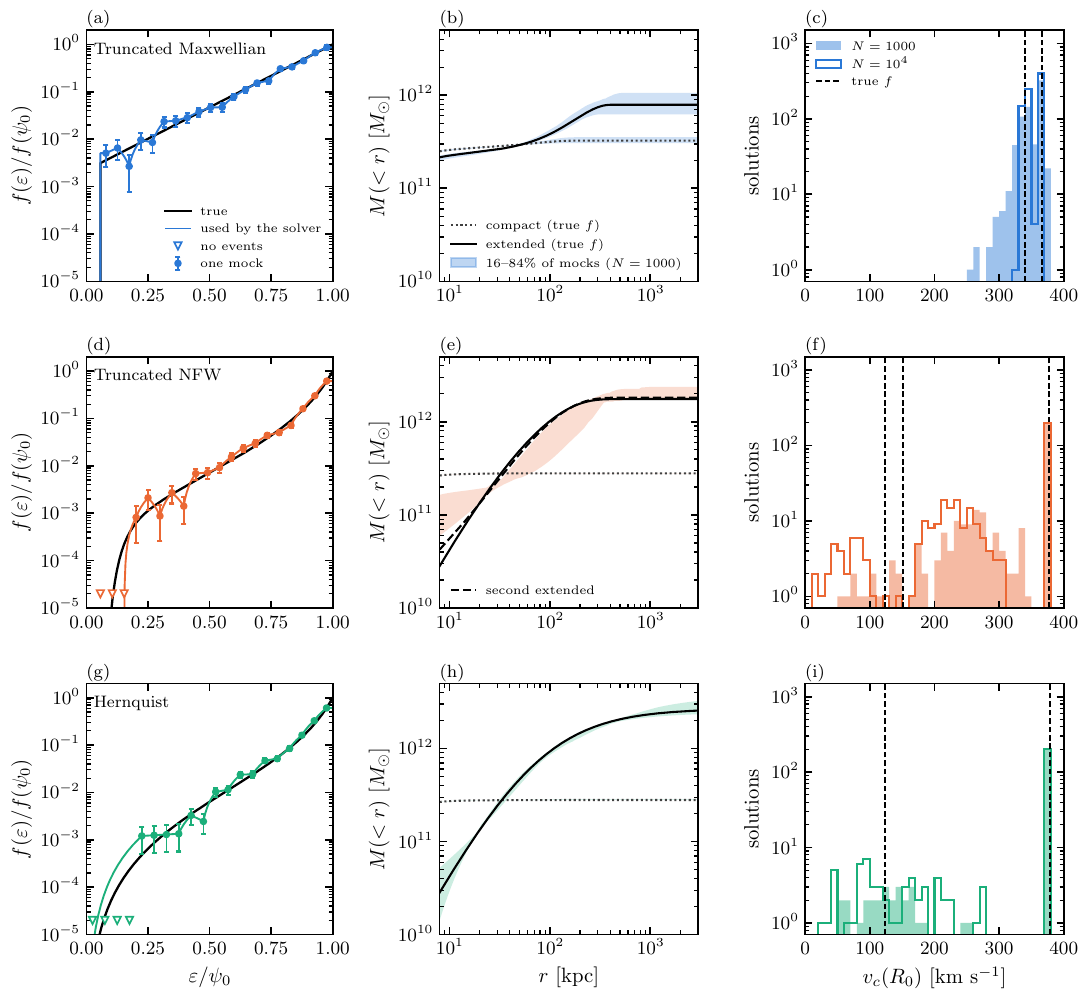}
\caption{
	Mock experiments for the three models of Sec.~\ref{sec:df} (rows), with the speeds sorted  into 20 bins of equal width in $\varepsilon$. 
    On the left we show the DF recovered from one mock of $N=1000$ events (points, with Poisson errors), normalized to the true $f$ (black) in the most bound bin, with open triangles marking bins without events. 
    The thin colored lines are the DFs used by the solver (Sec.~\ref{sec:errors}). 
	In the middle we show the enclosed mass of the solutions of the true $f$ (compact dotted, extended solid, and the second extended solution of the NFW model dashed), and the range from the 16th to the 84th percentile over the solutions of all mocks with $N=1000$ (shaded), where a solution counts as compact if most of its mass lies inside the Sun's orbit.
	The compact solution comes back closely in every model, while for the NFW and Hernquist models the extended solutions spread most in the mass inside the Sun's orbit, i.e. at $\Rz$. 
	On the right we show the circular speed at the Sun of every solution with a positive mass inside the Sun's orbit over 400 mocks (truncated Maxwellian) or 200 mocks (NFW and Hernquist), for $N = 1000$ (filled) and $N=10^4$ (outline). 
	The dashed lines are the solutions of the true $f$ (Table~\ref{tab:solutions}). 
	In every model the compact solution sits near $\vesc/\sqrt{2}$. 
    All mocks have the local density and $\psiz$ of Table~\ref{tab:params}. 
    }
\label{fig:uncert}
\end{figure}

We start with the local density and the escape speed.
The density is linear in $f$, so getting the local density wrong just multiplies $f$ by a constant, and each solution slides smoothly along the curves of Fig.~\ref{fig:density} (Sec.~\ref{sec:density}). Despite this simple behavior the effect can be quite dramatic. Notably the local density can change the number of solutions, see, e.g., Fig.~\ref{fig:density}(b).

The escape speed enters differently into the analysis. Effectively a detector measures speeds and not energies. The effective energy inside the gravitational well, $\varepsilon=\psiz - v^2/2$, therefore depends on the depth of the gravitational well, i.e. on the escape speed we assume.
Too low an escape speed means the fastest particles get cut from the data. 
If that error is bigger than the cutoff of $f$ at small $\varepsilon$ (for the models that have one), $f$ ends up nonzero at $\varepsilon=0$.
Far out the density then goes as $\rho \propto \psi^{3/2}$, and no halo with a finite mass is left (Sec.~\ref{sec:poisson}).
The truncated Maxwellian runs out of solutions before that point, as soon as the first peak of its shooting curve is below $\psiz$.
Too high an escape speed does the opposite, as $f$ is then zero for the most weakly bound energies, and the far outer halo disappears.
We tested this by holding each model's speed distribution fixed and shifting the escape speed.
An escape speed just a few km/s too high wipes out the extended solution of the NFW and Hernquist models (the compact one survives), and one roughly ten km/s too low leaves all three models without any solution.
The truncated Maxwellian copes better with an upward error, because its outer halo stops at its own cutoff anyway.
This sensitivity also makes the definition of the escape speed important.
Our $\psiz=\vesc^2/2$ assumes that the potential vanishes at infinity, whereas observational estimates often define the escape speed as the minimum speed needed to reach a finite radius, e.g. three virial radii in Ref.~\cite{Piffl2014}.
The difference can amount to tens of km/s and has to be accounted for when the measured escape speed is used.

A second source of error is that we only have a finite measurement precision of the speed distribution. In a typical wave-like DM experiment such as a cavity haloscope~\cite{Sikivie1983}, the limitations on this follow from the noise temperature of the experiment via the Dicke radiometer equation~\cite{Dicke:1946glx}. In the present paper we do not aim at a fully detailed discussion of this. We therefore simulate these effects by simply distributing a  
finite number of ``events'' over the speed distribution.\footnote{This also gives a simple statistical distribution for which the relative standard deviation of the power in individual bins of the speed distribution scales as $\sim 1/\sqrt{t}\sim 1/\sqrt{N}$, where $t$ and $N$ are the measurement time and number of events, respectively. It should therefore capture the essential behavior.}

For a mock experiment we draw $N$ speeds from Eq.~\eqref{eq:speeddist}, sort them into 20 bins that are equally wide in $\varepsilon$, divide out $4\pi v^2$ for $f$ in each bin, and then solve as before, with the local density and $\psiz$ left at their true values.\footnote{Since $d\varepsilon=v\,dv$, bins of equal width in speed would be widest in $\varepsilon$ near the escape speed, so we bin in $\varepsilon$ instead.}
In between bins $f$ is linear, with bins without events counted as zero. Below the lowest bin we hold it flat for the truncated models, while for the Hernquist model we extend it below the lowest bin with events as $\varepsilon^{5/2}$ (the power of the input halo), because a flat $f$ would once more give $\rho \propto \psi^{3/2}$ far out.

As Fig.~\ref{fig:uncert} shows, the bins closest to the escape speed catch only a few events, if any, which makes the recovered $f$ least reliable at small $\varepsilon$.
A thousand events are enough to find the compact solution at the true circular speed in nearly all NFW and Hernquist mocks, and in about nine out of ten for the truncated Maxwellian.
For the truncated Maxwellian we get the extended solution back too.
For the NFW and Hernquist models, though, the extended solutions are spread widely in circular speed and rarely land near the input halo, and ten times more events do not make this spread smaller.
In fact, with 20 bins the binning alone, with no noise at all, shifts the extended solution of the NFW model and removes the extended solution of the Hernquist model, so more events only help if the bins get finer too.

The reason is Eq.~\eqref{eq:psisplit}.
In the NFW and Hernquist models most of $\psiz$ comes from mass outside the Sun's orbit, so the mass inside is what is left over, a small difference between $\psiz$ and the outer part.
A small error in $f$ at small $\varepsilon$ changes the outer part by a small fraction of $\psiz$, but that is a big fraction of the mass inside the Sun's orbit, and so a big change in the circular speed.
The compact solution, on the other hand, has most of its mass inside the Sun's orbit and hardly feels the same error.

\section{Discussion and conclusions}
\label{sec:discussion}

In this work, we looked at how much a measurement of the local DM speed distribution tells us about the halo outside the Sun's orbit.
In experiments aiming for the detection of wave-like DM, e.g. in a haloscope, such a measurement would be possible quite soon after an initial discovery~\cite{OHare2017,Foster2018}. In addition to the speed distribution, we took the local density and the escape speed as extra inputs. For simplicity we also assumed a spherical, isotropic halo in equilibrium. 
Under these assumptions the density at any point outside the Sun's orbit is determined by a suitable integral over the speed distribution (essentially the inverse of Eddington's formula). Together with the Poisson equation the reconstruction then turns into a boundary-value problem where the escape speed fixes the potential at the Sun and the total mass is required to be finite.

Interestingly, depending on the used speed distribution, we find more than one solution to this problem, or none at all.
This is rooted in the non-linearity of the main differential equation and can be understood by comparing to a simplified case (a power-law distribution function) that results in a Lane--Emden equation~\cite{Chandrasekhar1939}.

In practice we use three example distributions modeled from approximate halo models (truncated Maxwellian, truncated NFW and Hernquist). Typically, we find one compact solution and at least one extended solution, and how many more there are depends on the fall-off of the distribution at the high-speed end.
To select the physically realized solution, one can supply additional information, e.g. the circular speed with which stars rotate around the center of the Galaxy or equivalently the mass inside the Sun's orbit.

Of course, our work can be extended and made more realistic in many different directions. A first step is certainly a more quantitative treatment of the effects of measurement uncertainties beyond the simple example cases discussed in Sec.~\ref{sec:errors}, studying the amount of information that can be realistically obtained from existing and near-future experiments. Importantly, we have made several simplifications and assumptions. Notably, we have neglected the presence of ordinary matter outside the Sun's orbit. Inclusion of this should be relatively straightforward as an additional component of the density in the Poisson equation. Treating the density of ordinary matter as observed~\cite{McMillan:2016jtx} then supplies enough information to solve the Poisson equation. Including more information, e.g. the velocities of ordinary matter, can provide additional information that allows for important consistency checks~\cite{Wang:2019ubx}. A further interesting direction could also be to give up the assumption of sphericity and, e.g. include information on directional velocity distributions which, at least in part, may also be experimentally accessible.
Similarly, the assumption of equilibrium deserves scrutiny.
The Large Magellanic Cloud both adds its own DM particles to the high-speed tail at the Sun and perturbs the DM of the Milky Way~\cite{Besla:2019xbx,Donaldson:2021byu,Smith-Orlik:2023kyl}.
This affects precisely the fastest particles, on which our reconstruction of the outer halo relies most.
In addition, the local DM may contain radially anisotropic components such as the Gaia Sausage~\cite{Belokurov:2018vpl,Helmi:2018hnh,Necib:2018iwb,Evans2019}, which go beyond our assumption of isotropy.

That said, the main message of our paper is that after a discovery of wave-like dark matter, the door is open to get a wealth of information by using dark matter as a new messenger for astrophysics. Concretely, measurements of the speed distribution, as they can be done in many setups to detect wave-like dark matter, could provide a significant amount of information on the whole Galactic halo outside the orbit of the Sun.

\section*{Acknowledgments}

J.J. would like to very much thank V. Dandoy and V. Montoya for useful discussions in the initial stages of the project.

In preparing this paper, we used generative AI, in particular Claude Opus 5.5 by Anthropic, to draft and revise parts of the text, to improve its language and structure, and to search for, suggest and summarize relevant literature.
We also used it to check the manuscript for errors and inconsistencies in equations, numerical values, tables and figures, and to suggest further points of discussion.
Claude Opus 5.5 and ChatGPT (GPT-5.5) by OpenAI helped to write and speed up parts of the numerical code and the plotting scripts.
AI-generated content and suggestions were checked by the authors, who take full responsibility for this paper, although, being human, they can make errors too.

\bibliographystyle{utphys}
\bibliography{references}

\end{document}